 \documentclass[twocolumn,showpacs,nofootinbib]{revtex4}

\usepackage[latin1]{inputenc}
\usepackage{graphicx}%
\usepackage{dcolumn}
\usepackage{amsmath}

\makeatletter
\def\btt#1{\texttt{\@backslashchar#1}}%
\DeclareRobustCommand\bblash{\btt{\@backslashchar}}%
\makeatother

\begin{document}

  \title{Linear Stability of Homogeneous Vehicle Traffic in the Framework of Three-Phase Traffic Theory}
	
  

\author{Boris S. Kerner $^1$ and Sergey L. Klenov$^2$}

 \affiliation{$^1$
Physics of Transport and Traffic, University Duisburg-Essen,
47048 Duisburg, Germany}

       \affiliation{$^2$
Moscow Institute of Physics and Technology,
Department of Physics, 141700 Dolgoprudny, Moscow Region, Russia}

 \begin{abstract}
We present an analytical study of the linear stability of steady-state traffic flow within the framework of three-phase traffic theory. Classical (standard) traffic flow models---such as the General Motors (GM), Gipps, optimal velocity (OV), and intelligent driver (IDM) models---rely on linear instability driven by vehicle overdeceleration (overbraking) above a critical density or flow rate. Motivated by empirical
 phenomena such as the nucleation of free-to-synchronized (F$\rightarrow$S) phase transitions at bottlenecks and the persistence of synchronized flow without wide moving jams, 
three-phase traffic theory postulates a fundamentally different hypothesis: any steady state of either free flow or synchronized flow---in which all vehicles move at a time-independent speed---is linearly stable, requiring a finite-amplitude disturbance (nucleus) to trigger instability. 
We prove analytically that any steady flow state within the two-dimensional (2D) indifferent zone of car-following---bounded by the synchronization space gap and the safe space gap---is linearly stable regardless of flow rate, density, vehicle speed, or arbitrary random heterogeneity in inter-vehicle space gaps across the platoon. These results substantiate the core stability postulates of three-phase traffic theory and clarify the nucleation nature of phase transitions previously observed in microscopic three-phase simulations. Furthermore, we identify a speed disturbance mode   with a zero growth rate  (\(\lambda_0 = 0\)), corresponding to a uniform shift in the steady speed of the entire vehicle platoon. Although mathematically simple, this neutral zero-eigenvalue mode provides the exact physical mechanism allowing a platoon with general, spatially heterogeneous space gaps in free or synchronized flow to drift across the 2D steady-state region without losing stability. The traffic research community has frequently criticized three-phase traffic models for being purely numerical and therefore overly complex to study analytically. In this paper, we provide a concise and transparent analytical proof that demystifies the theory and makes its foundational mechanics accessible to the broader scientific community.
\end{abstract} 

 \maketitle

\section{Introduction
\label{Introduction}}

The standard paradigm of vehicular traffic theory, established in the late 1950s by Herman, Gazis, Montroll, Potts, and Rothery~\cite{GM_Com1,GM_Com2,GM_Com3} alongside Kometani and Sasaki~\cite{KS,KS1,KS2,KS4}, assumes that initially homogeneous traffic becomes linearly unstable once the flow rate or density exceeds a critical threshold. In this framework, infinitesimal speed disturbances grow via vehicle overdeceleration (overbraking), which is treated as the primary mechanism of traffic breakdown. This instability paradigm underpins most classical traffic models, including those of Newell~\cite{Newell}, Gipps~\cite{Gipps1981,Gipps1986}, Wiedemann~\cite{Wiedemann}, Payne~\cite{Payne_1,Payne_2}, Aw and Rascle~\cite{Aw-Raschle}, Nagel and Schreckenberg~\cite{Nagel_S}, Bando et al.~\cite{Bando_1,Bando,Bando_2,Bando_3}, Nagatani~\cite{Nagatani_1,Nagatani_2}, Treiber et al.~\cite{Treiber}, Krau{\ss}~\cite{Krauss,Kra_PhD}, and Jiang et al.~\cite{Jiang2001}.
There are a huge number of other microscopic and macroscopic
traffic flow models in which traffic breakdown is simulated through
the classical traffic instability caused by vehicle overdeceleration
(see, e.g., papers~\cite{Barlovic,Chen2012A,Chen2012B,Chen2014,Ngoduy2013A,Ngoduy2015A,Ngoduy2019A,Bouadi2022A} and reviews~\cite{Gartner2,ElefteriadouBook2014_Int1,Sch,Brockfeld2003,Bellomo,Ferrara2018A,Leu,Mahnke,MahnkeKLub2009A,Schadschneider2011,Saifuzzaman2015A,Nagel2003A,Nagatani_R,Ashton,Drew,Gerlough,Gazis,Barcelo2010,DaihengNi,Treiber-Kesting,Kessels,Helbing,Brackstone1999,Shvetsov2003,Maerivoet2005,Piccoli2009,Review_Mic-Mod_2025,Review_Gipps_2015,Review_Mic_Mod_China_2022}).

Motivated by empirical phenomena---specifically the nucleation of free-to-synchronized (F$\rightarrow$S) phase transitions at bottlenecks and the existence of synchronized flow without wide moving jams---three-phase traffic theory introduced by Kerner~\cite{Kerner1998B,Kerner1999B,Kerner2000} postulates a fundamentally different hypothesis: both free and synchronized flows are linearly stable, requiring a finite-amplitude disturbance (nucleus) to initiate phase transitions (see for reviews~\cite{KernerBook1,KernerBook2}). Although three-phase microscopic models~\cite{KKl,KKW} are often viewed as purely numerical or analytically intractable, we present a concise analytical proof demonstrating why the two-dimensional (2D) indifferent zone of car-following in three-phase theory---bounded by the synchronization space gap and the safe space gap---yields unconditional linear stability across all flow rates, densities, speeds, and arbitrary random heterogeneity in inter-vehicle space gaps. We thereby explain why traffic disturbances must exceed a critical amplitude to nucleate instability. We also resolve the physical role
 of the neutral   disturbance mode  (\(\lambda_0 = 0\)): rather than being a trivial mathematical artifact, it is the exact mechanism enabling a vehicle platoon---even with spatially heterogeneous space gaps---to drift within the 2D steady-state region without losing stability.

Resolving this foundational contrast between overbraking-driven instability and nucleation-driven phase transitions is particularly urgent in the era of automated vehicles and artificial intelligence (AI). Because real-world field data for mixed traffic remain scarce, researchers rely heavily on simulations of human-driven vehicles to evaluate AI-supported automated control. Using a microscopic model built on an invalid instability mechanism risks yielding misleading conclusions about how automated vehicles affect real-world traffic stability.


\section{Model of Steady States of Free and Synchronized Flows \label{TPACC_model_sec}}

\begin{figure} 
\begin{center} 
\includegraphics[width = 7.9 cm]{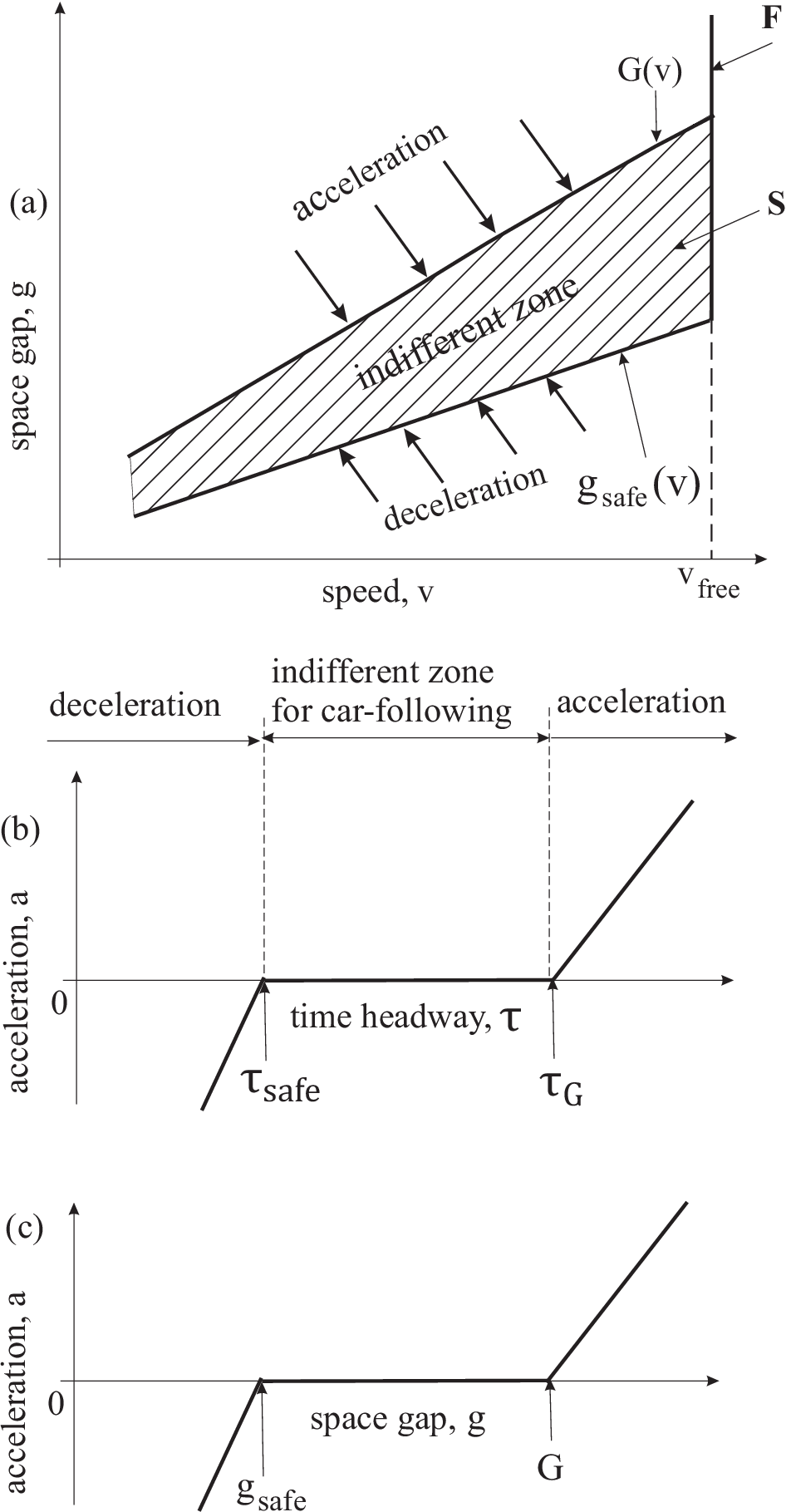} 
\caption{Qualitative presentation of the indifferent zone for car-following driver behavior in three-phase traffic theory~\cite{KernerBook1,KernerBook2}:
(a) A part of steady states of traffic flow (hatched 2D region) in the space-gap--speed plane.
 (b, c) Possible qualitative character of vehicle acceleration or deceleration
as functions of  time headway $\tau$ (b) and space gap $g$ (c): Under conditions (\ref{g_G_indif})
the vehicle acceleration $a=0$ at $\Delta v=0$, at $g>G$  the vehicle accelerates, whereas  at $g<g_{\rm safe}$ the vehicle decelerates. Here, \(g_{\rm safe}(v)\) and \(G(v)\) denote the speed dependencies of the safe and synchronization space gaps, respectively, while F denotes free flow and S denotes synchronized flow. In general, the free-flow speed depends on the average space gap (i.e., traffic density); however, to simplify the illustration of the 2D steady-state region in (a), free flow (F) is drawn as a vertical line at a constant maximum free-flow speed \(v_{\mathrm{free}}\) independent of the average space gap. This simplification does not affect the mathematical results, which remain valid for any realistic density dependence of the free-flow speed.} 
\label{IZ_tau_g} 
\end{center} 
\end{figure}

A steady state of either free flow or synchronized flow is defined as a traffic state in which all vehicles move at the same time-independent speed \(v > 0\). In an elementary single-lane car-following model within the framework of three-phase traffic theory, the longitudinal acceleration (or deceleration) \(a\) of a vehicle is governed by~\cite{KernerBook1,KernerBook2} (Fig.~\ref{IZ_tau_g}):

\begin{equation} 
a = K_{\Delta v}(g, v, v_{\ell})\Delta v \quad \textrm{at} \quad g_{\rm safe} \leq g \leq G, 
\label{g_v_g_min1} 
\end{equation} 
\begin{equation} a = a_{\rm G}(g, v, v_{\ell}) \quad \textrm{at} \quad g > G, 
\label{g_v_g_min2}
 \end{equation} 
\begin{equation}
 a = a_{\rm safety}(g, v, v_{\ell}) \quad \textrm{at} \quad g < g_{\rm safe},
 \label{g_v_g_min3}
 \end{equation}
where \(K_{\Delta v} > 0\) is a dynamic sensitivity coefficient, 
\begin{equation} 
\Delta v = v_{\ell} - v 
\label{delta-v}
 \end{equation}
is the speed difference between the preceding vehicle (\(v_{\ell }\)) and the following vehicle (\(v\)),
space gap between vehicles $g$ is determined through the obvious formula $g=v \tau$, $\tau$ is time headway between vehicles, we assume through the paper
that the vehicle speed $v>0$; $g=x_{\ell} - x - d$, $x$ and $x_{\ell}$  are, respectively, the coordinates of
the vehicle and the preceding vehicle, $d$ is the vehicle length;  \(G(v)\) is the synchronization space gap, and \(g_{\rm safe}(v)\) is the safe space gap, satisfying \(G(v) > g_{\rm safe}(v)\) for \(v > 0\). Here, \(a_{\rm G}(g, v, v_{\ell})\) represents vehicle acceleration/deceleration at large space gaps (\(g > G\)), while \(a_{\rm safety}(g, v, v_{\ell})\) represents safety acceleration/deceleration at small space gaps (\(g < g_{\rm safe}\)). 

The indifferent zone of car-following is defined by the condition [Fig.~\ref{IZ_tau_g}(a)]:
\begin{equation}
 g_{\rm safe} \leq g \leq G. 
\label{g_G_indif}
 \end{equation}
Within this indifferent zone, there exists an infinite two-dimensional (2D) continuum of steady states of free and synchronized flows [hatched region in Fig.~\ref{IZ_tau_g}(a)], where \(\Delta v = v_{\ell} - v = 0\) and thus \(a = 0\). In any such steady state, all vehicles share the same time-independent speed \(v\), whereas the inter-vehicle space gap \(g\) may vary arbitrarily within the bounds of Eq.~(\ref{g_G_indif}). Equivalently, the net time headway \(\tau = g/v\) (for \(v > 0\)) satisfies [Fig.~\ref{IZ_tau_g}(b)]:
\begin{equation} 
\tau_{\rm safe} \leq \tau \leq \tau_{\rm G}, 
\label{tau_indif} 
\end{equation}
where \(\tau_{\rm safe} = g_{\rm safe}/v\) and \(\tau_{\rm G} = G/v\) are the safe and synchronization time headways, respectively.
Steady states of free and synchronized flows are always homogeneous in speed, even though inter-vehicle space gaps can be spatially non-homogeneous across the platoon. Throughout this paper, the term ``homogeneous traffic flow'' refers strictly to this speed-homogeneous steady state.

Note that Eqs.~(\ref{g_v_g_min1})--(\ref{g_v_g_min3}) govern general longitudinal dynamics,
 while steady states (\(a=0\), \(\Delta v=0\)) emerge specifically inside the indifferent zone.
In accordance with three-phase traffic theory~\cite{KernerBook1}, as follows from
the system of equations  (\ref{g_v_g_min1})--(\ref{g_v_g_min3}), no steady states exist outside the indifferent zone.

The analytical stability results derived in Sec.~\ref{Anal_Stable} apply to both human-driven traffic and automated driving systems designed within the three-phase framework. In particular, Eq.~(\ref{g_v_g_min1}) forms the core longitudinal control law of three-phase adaptive cruise control (TPACC)~\cite{Kerner2018A}, ensuring that platoons of TPACC-equipped vehicles inherit this unconditional linear stability within the indifferent zone (explicit functional forms of \(K_{\Delta v}(g, v, v_{\ell})\), \(a_{\rm G}(g, v, v_{\ell})\), and \(a_{\rm safety}(g, v, v_{\ell})\) used in numerical simulations of TPACC platoons are given in~\cite{KKl2025A,Kerner2026A}).

 \section{Linear Stability of Steady States of Free and Synchronized Flows of Identical Vehicles \label{Anal_Stable}}

\subsection{Linearized Equations and Characteristic Equation for Arbitrary Space Gaps in Steady-State}

Consider a steady-state flow of \(N\) (\(N > 1\)) identical vehicles.
To perform linear stability analysis, we consider steady states lying strictly in the interior of the indifferent zone, 
\begin{equation} 
g_{\rm safe}(v) < g_j < G(v), \quad j = 1, 2, \dots, N, 
\label{g_G_indif_b} 
\end{equation}
where \(v\) is the uniform steady-state vehicle speed and \(g_{j}\) is the steady-state space gap of vehicle \(j\) (which may differ from vehicle to vehicle across the platoon).
For any such interior steady state, sufficiently small disturbances in space gap and speed remain entirely within the indifferent zone, so the linearized dynamics are governed exclusively by Eq.~(\ref{g_v_g_min1}).
The boundary curves \(g = g_{\rm safe}(v)\) and \(g = G(v)\) are excluded from standard linearization because the piecewise acceleration law [Eqs.~(\ref{g_v_g_min1})--(\ref{g_v_g_min3})] is non-differentiable across these boundaries.

A peculiarity of the analysis is that while the speed of all vehicles is the same in the steady state, space gaps can be randomly distributed between vehicles within the gap range (\ref{g_G_indif_b}). In other words, space gaps may differ from vehicle to vehicle across the platoon. For this reason, the dynamic sensitivity coefficient \(K_{\Delta v}(g, v, v)\) in Eq.~(\ref{g_v_g_min1}) can take different values for different vehicles within the same steady state.

We consider the steady-state flow of    vehicles moving along a homogeneous circular road.
Let \(\delta v_{j}(t)\) and \(\delta g_j(t)\) denote small disturbances of the speed and space gap of vehicle \(j\) from their steady-state values \(v\) and \(g_{j}\).
Then, small variations of acceleration/deceleration are $\delta a_{j}=d \delta v_{j}/dt$.
Expanding Eq.~(\ref{g_v_g_min1}) to first order around the steady state and noting that
the steady-state speed difference vanishes (\(\Delta v = v_{\ell} - v = 0\)), 
all partial derivatives of \(K_{\Delta v}(g, v, v_{\ell})\)
drop out~\footnote{In three-phase traffic theory, the synchronization space gap \(G\) and/or the safe space gap \(g_{\mathrm{safe}}\) generally depend on both the vehicle speed \(v\) and the speed difference \(\Delta v = v_{\ell} - v\).
This generalization accounts for vehicle approach dynamics: when approaching a slower-moving preceding vehicle
(\(\Delta v < 0\)), as \(\Delta v\) becomes more negative,
\(G(v, \Delta v)\) decreases toward \(g_{\mathrm{safe}}\)
(narrowing the indifferent zone \(G - g_{\rm safe}\) while maintaining \(G > g_{\rm safe}\)),
whereas \(g_{\rm safe}(v, \Delta v)\) increases so that safety deceleration begins earlier and
prevents excessively strong braking when \(g < g_{\rm safe}\). Such   dependencies are incorporated, for example, in the stochastic three-phase microscopic
 model~\cite{KKl}. In this general case, conditions~(\ref{g_G_indif_b}) becomes \(g_{\rm safe}(v, \Delta v) < g_j < G(v, \Delta v)\).
Nevertheless, because \(\Delta v = 0\) in any steady state, sufficiently small disturbances around any interior steady state \(g_{\rm safe}(v, 0) < g_j < G(v, 0)\) remain strictly inside the generalized indifferent zone, and all linear stability results derived here remain unchanged.}: 
\begin{equation} 
\begin{split} 
\frac{d \delta v_{j}}{dt} &= \Delta v \left( \frac{\partial K_{\Delta v}}{\partial g}\delta g_j + \frac{\partial K_{\Delta v}}{\partial v}\delta v_j + \frac{\partial K_{\Delta v}}{\partial v_{\ell}}\delta v_{j-1} \right) + \\ & K_{\Delta v, j}(\delta v_{j-1} - \delta v_j) = K_{\Delta v, j}(\delta v_{j-1} - \delta v_j), 
\end{split} 
\label{linear_exp} 
\end{equation} 
where 
\begin{equation} 
K_{\Delta v, j} \equiv K_{\Delta v}(g_j, v, v) > 0 
\label{K_j_def} 
\end{equation}
is the dynamic sensitivity coefficient of vehicle \(j\) evaluated at its steady-state space gap \(g_{j}\) and speed \(v\).
Consequently, the speed disturbances \(\delta v_j(t)\) decouple from the space-gap disturbances \(\delta g_j(t)\) and evolve according to
\begin{equation} 
\frac{\mathrm{d}\delta v_{j}}{\mathrm{d}t} = K_{\Delta v, j}(\delta v_{j-1} - \delta v_{j}), \quad j = 2, 3, \dots, N+1, 
\label{small_dis} 
\end{equation} 
subject to the periodic boundary condition on the circular road: 
\begin{equation} 
\delta v_{1}(t) = \delta v_{N+1}(t), 
\label{boundary_f} 
\end{equation}
meaning that the vehicle preceding vehicle \(j=1\) is vehicle \(j=N\) (and vehicle \(j=N+1\) is identified with \(j=1\)).

Substituting the exponential ansatz
\begin{equation} 
\delta v_{j}(t) = c_{j}\exp(\lambda t), \quad j =  2,3, \dots, N+1, 
\label{ansatz} 
\end{equation}
into Eq.~(\ref{small_dis}) and dividing by \(\exp(\lambda t)\) yields
\begin{equation} 
\lambda c_{j} = K_{\Delta v, j}(c_{j-1} - c_{j}), \quad j = 2, 3, \dots, N+1, 
\label{ansatz_} 
\end{equation}
where 
\begin{equation} 
  c_1 = c_{N+1}. 
\label{ansatz_boundary} 
\end{equation}
Noting that \(\lambda = -K_{\Delta v, j}\) yields only the trivial solution \(c_j = 0\), we rewrite Eq.~(\ref{ansatz_}) as the recurrence relation
\begin{equation} 
c_{j} = \frac{c_{j-1}}{1 + \lambda / K_{\Delta v, j}}, \quad j = 2, 3, \dots, N+1.
 \label{ansatz2} 
\end{equation}
Solving Eq.~(\ref{ansatz2}) recursively from \(j=2\) gives  
\begin{equation}   
c_{j} = \frac{c_{1}}{\displaystyle\prod_{k=2}^{j}\left(1 + \frac{\lambda}{K_{\Delta v, k}}\right)}, \quad j = 2, 3, \dots, N+1. 
\label{ansatz3} 
\end{equation}
Evaluating Eq.~(\ref{ansatz3}) at \(j = N+1\) and applying the periodic boundary condition \(c_{N+1} = c_1\) [Eq.~(\ref{ansatz_boundary})]
for nontrivial disturbances (\(c_1 \neq 0\)), we arrive at the exact characteristic equation for arbitrary steady-state space gaps \(g_{j}\):
\begin{equation}
 \prod_{j=1}^{N}\left(1 + \frac{\lambda}{K_{\Delta v, j}}\right) = 1. 
\label{ansatz4}
 \end{equation}

\subsection{Proof of Unconditional Linear Stability for Heterogeneous Space Gaps in Steady States}

We now prove that every root \(\lambda \) of Eq.~(\ref{ansatz4}) satisfies \(\text{Re}(\lambda) \le 0\) for arbitrary positive values \(K_{\Delta v, j} > 0\).
Writing \(\lambda = \sigma + i\omega\) with real part (growth rate) \(\sigma = \text{Re}(\lambda)\) and imaginary part (frequency) \(\omega = \text{Im}(\lambda)\), the squared modulus of each factor in Eq.~(\ref{ansatz4}) is
\begin{equation}
 \left\vert{}1 + \frac{\lambda}{K_{\Delta v, j}}\right\vert{}^2 = \left(1 + \frac{\sigma}{K_{\Delta v, j}}\right)^2 + \left(\frac{\omega}{K_{\Delta v, j}}\right)^2. \label{modulus_sq} 
\end{equation}
Suppose for contradiction that \(\sigma = \text{Re}(\lambda) > 0\). Because \(K_{\Delta v, j} > 0\) for every vehicle \(j\), each factor strictly satisfies \(1 + \sigma / K_{\Delta v, j} > 1\), and therefore
\begin{equation}
\left|{}1+\frac{\lambda }{K_{\Delta v,j}}\right|{}>1\quad \text{for\ all\ }j=1,2,3,\dots ,N.
\end{equation}
Taking the modulus of Eq.~(\ref{ansatz4}) then yields
\begin{equation}
\prod _{j=1}^{N}\left|{}1+\frac{\lambda }{K_{\Delta v,j}}\right|{}>1,
\end{equation}
which contradicts Eq.~(\ref{ansatz4}). Consequently, \(\text{Re}(\lambda) > 0\) is impossible.
Moreover, if \(\sigma = \text{Re}(\lambda) = 0\) (\(\lambda = i\omega\)), Eq.~(\ref{modulus_sq})
 gives 
\begin{equation} 
\vert{}1 + i\omega / K_{\Delta v, j}\vert{}^2 = 1 + (\omega / K_{\Delta v, j})^2 \ge 1,
\end{equation}
with equality holding for all \(j\) if and only if \(\omega = 0\). 

Thus, denoting the \(N\) eigenvalues of Eq.~(\ref{ansatz4}) by
 \begin{equation}
   \lambda_m, \quad m = 0, 1, \dots, N-1,  
 \end{equation} 
 the only eigenvalue with zero real part is the simple root \(\lambda_0 = 0\), 
while all remaining \(N-1\) eigenvalues satisfy \(\text{Re}(\lambda_m) < 0\) (\(m = 1, \dots, N-1\)). 
Every steady state within the indifferent zone (\ref{g_G_indif_b})---even with arbitrary random heterogeneity in space gaps \(g_{j}\)---is therefore unconditionally free from linear instability for any positive sensitivity function \(K_{\Delta v}(g, v, v) > 0\).

\subsection{Neutral Mode \(m=0\) \label{Mode_m_0_Sec}}

For arbitrary steady-state space gaps \(g_{j}\), the zero-eigenvalue mode \(\lambda_0 = 0\) (\(m=0\)) yields \(c_1 = c_2 = \dots = c_N\) in Eq.~(\ref{ansatz3}), corresponding to a uniform, non-decaying shift in the speed of the entire vehicle platoon. Thus, an infinitesimal uniform disturbance shifts the system neutrally from a steady state at speed \(v\) to an adjacent steady state at speed \(v + c_1\) within the indifferent zone (\ref{g_G_indif_b}).

 Together with neutral shifts in the inter-vehicle space-gap disturbances \(\delta g_j(t)\) [which obey the kinematic relation \(\mathrm{d}(\delta g_j)/\mathrm{d}t = \delta v_{j-1} - \delta v_j = 0\) for \(j = 2, \dots, N+1\) once vehicle speeds equalize], this zero-eigenvalue mode provides the dynamical mechanism for random ``walking'' within the two-dimensional (2D) region of steady states when stochastic fluctuations are present. Note that
the neutral mode \(\lambda_0 = 0\) (\(m=0\)) and the resulting random ``walking'' across the 2D steady-state region hold for general, spatially heterogeneous space gaps (\(g_1 \neq g_2 \neq \dots \neq g_N\)).

\subsection{Exact Spectrum for Equal Space Gaps}

In the special case where all vehicles share the same steady-state space gap (\(g_2 = g_3 = \dots = g_{N+1} = g\)), all sensitivity coefficients coincide, \(K_{\Delta v, j} = K_{\Delta v} \equiv K_{\Delta v}(g, v, v)\), and Eq.~(\ref{ansatz4}) reduces to
\begin{equation} 
 (1 + \lambda / K_{\Delta v})^N = 1. 
\end{equation}
 Its \(N\) roots give the closed-form eigenvalue spectrum
\begin{equation} 
\begin{split}
\lambda_m = K_{\Delta v}\left[-1 + \cos\left(\frac{2\pi m}{N}\right) + i \sin\left(\frac{2\pi m}{N}\right)\right], \\    m = 0, 1, \dots, N-1, 
\end{split}
\label{ansatz6} 
\end{equation} 
whose real parts are 
\begin{equation} 
\text{Re}(\lambda_m) = - 2 K_{\Delta v} \sin^{2}\left(\frac{\pi m}{N}\right) \leq 0, \quad m = 0, 1, \dots, N-1.
 \label{ansatz7} 
\end{equation}

For a large number of vehicles (\(N \gg 1\)), the long-wavelength modes near \(\lambda_0 = 0\) (\(m/N \ll 1\)) obey the asymptotic dispersion relation
\begin{equation} 
\lambda_m \approx K_{\Delta v}\left[i\frac{2\pi m}{N} - 2\left(\frac{\pi m}{N}\right)^2\right] \quad \text{for} \quad \frac{m}{N} \ll 1, 
\label{ansatz8} 
\end{equation}
so that they decay slowly with damping rate \(\text{Re}(\lambda_m) \approx -2 K_{\Delta v}(\pi m / N)^2\) and are spaced along the imaginary axis at uniform intervals of \(2\pi K_{\Delta v} / N\).

\section{Discussion}

As we discuss in this section below,
although Sec.~\ref{Anal_Stable} relies on concise analytical methods,
 its results directly substantiate the core stability postulates 
of three-phase traffic theory~\cite{Kerner1998B,Kerner1999B,Kerner2000} and clarify the nucleation nature of phase transitions observed in both microscopic three-phase simulations~\cite{KKl,KKW} and empirical traffic data. 

\subsection{Traffic Instability vs. Traffic Stability---A Fundamental Contrast in Traffic Theory \label{Contradiction_S}}

In standard traffic flow theory (see reviews~\cite{Gartner2,ElefteriadouBook2014_Int1,Sch,Brockfeld2003,Bellomo,Ferrara2018A,Leu,Mahnke,MahnkeKLub2009A,Schadschneider2011,Saifuzzaman2015A,Nagel2003A,Nagatani_R,Ashton,Drew,Gerlough,Gazis,Barcelo2010,DaihengNi,Treiber-Kesting,Kessels,Helbing,Brackstone1999,Shvetsov2003,Maerivoet2005,Piccoli2009,Review_Mic-Mod_2025,Review_Gipps_2015,Review_Mic_Mod_China_2022}),
 there exists a critical (threshold) flow rate or vehicle density above which
 a steady state of traffic flow becomes linearly unstable with respect to infinitesimal disturbances. 

Conversely, three-phase traffic theory postulates (see review~\cite{KernerBook1}) that any steady state of free or synchronized flow is linearly stable.
The analytical derivation in Sec.~\ref{Anal_Stable} mathematically confirms this postulate: there is {\it no} critical flow rate or vehicle density at which a steady state becomes linearly unstable to infinitesimal disturbances. Even at the maximum possible flow rate (or vehicle density) within a steady state of free or synchronized flow satisfying conditions (\ref{g_G_indif_b}), the flow remains linearly stable.

\subsection{Nucleation as a Necessary Condition for Traffic Instability \label{Nucleus_S_J}}

A direct consequence of this linear stability proof is that traffic instability cannot arise from infinitesimal noise; instead, it requires a finite-amplitude disturbance (a nucleus).
 Without such a nucleus, steady states of free and synchronized flows remain linearly stable against small disturbances.
This mathematical result substantiates a central hypothesis of three-phase traffic theory:
 phase transitions in steady-state traffic flow are inherently nucleation-driven. 

Specifically, by proving that arbitrary steady states within the indifferent zone 
(\ref{g_G_indif_b})---even those with arbitrary random heterogeneity in space gaps \(g_{j}\)---are linearly stable, 
our analysis demonstrates why a traffic disturbance must exceed a critical finite amplitude to trigger instability or 
initiate a phase transition, rather than growing spontaneously from infinitesimal fluctuations. 
This aligns directly with microscopic three-phase simulations~\cite{KKl,KKW} and 
empirical observations of phase transitions in real-world traffic reviewed in~\cite{KernerBook1,KernerBook2}.

\subsection{Neutral Speed  Disturbance Mode m=0---Random ``Walking'' within 2D Steady States \label{Mode_m_0_S}}

Rather than being a trivial mathematical artifact, the neutral   speed disturbance mode
 \(\lambda_0 = 0\) (\(m=0\)) plays a crucial physical role: it provides the exact dynamical mechanism 
enabling a vehicle platoon to drift across the two-dimensional (2D) steady-state region without losing linear stability. 

It should be emphasized that according to Sec.~\ref{Mode_m_0_Sec}, 
the neutral mode (\(\lambda_0 = 0\)) and the resulting random ``walking'' across
 the 2D steady-state region (\ref{g_G_indif_b}) hold for general, spatially heterogeneous space gaps in the vehicle platoon, 
i.e., even for platoons with arbitrary random heterogeneity in space gaps \(g_{j}\).

This property of the neutral mode provides a mathematical foundation for the three-phase hypothesis (see Secs.~4.3.3 and 4.3.4 of~\cite{KernerBook1}) that dynamic synchronized flow states undergo random spatiotemporal transformations (``walking'') within the indifferent zone of car-following [Eq.~(\ref{g_G_indif})].

 Specifically, neutral drift along the $m=0$ mode allows synchronized flow speed 
and density to fluctuate randomly while preserving linear stability, accounting for the complex 
spatiotemporal patterns observed in microscopic three-phase simulations and real-world traffic data~\cite{KernerBook1}.

\subsection{Absence of  Moving Jam Emergence in Free and Synchronized Flows \label{No_S_J_Instability}}

\begin{figure*}
 \begin{center}
 \includegraphics[width = 10.5 cm]{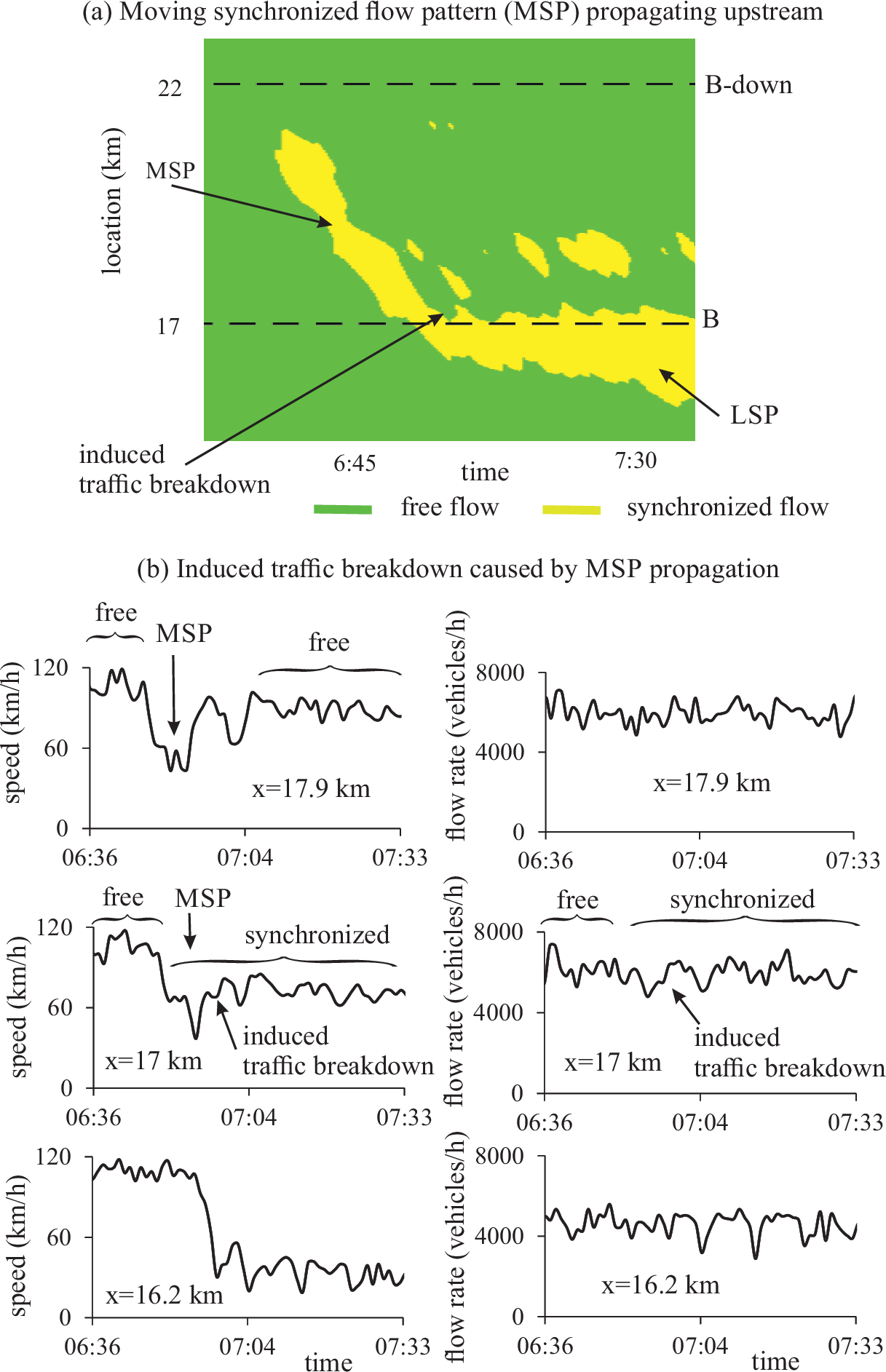} 
\end{center} 
\caption[]{Empirical traffic data demonstrating both the persistence of synchronized flow without spontaneous moving jams and the nucleation nature of traffic breakdown (F$\rightarrow$S transition) at a bottleneck. (a) Empirical speed data from road detectors
 averaged across the road are presented in space and time in free
flow (green) and synchronized flow (yellow).  (b) 1-min averaged speed (left) and total flow rate across the road (right) corresponding to (a) at three detector locations; ``free'' and ``synchronized'' denote free flow and synchronized flow, respectively. Adapted from~\cite{KernerBook1,KernerBook2}.} 
\label{20041998_MSP} 
\end{figure*}

The linear stability proof in Sec.~\ref{Anal_Stable} also substantiates 
the three-phase postulate that  moving jams do not necessarily emerge spontaneously in free or synchronized flows. An empirical illustration of synchronized flow persisting without   moving jams is shown in Fig.~\ref{20041998_MSP}.

In Fig.~\ref{20041998_MSP}(a), a moving synchronized flow pattern (MSP) originates at a downstream off-ramp bottleneck (B-down) and propagates upstream. When the MSP reaches the upstream on-ramp bottleneck (B), it acts as a finite-amplitude nucleus that induces traffic breakdown 
(an F\(\rightarrow \)S transition) at bottleneck B [Fig.~\ref{20041998_MSP}(b), \(x = 17.0\)~km], 
forming a localized synchronized flow pattern (LSP) [Fig.~\ref{20041998_MSP}(b), \(x = 17.0\) and \(16.2\)~km]. Unlike a   moving jam---where the flow rate drops sharply---the flow rate within empirical synchronized flow remains nearly identical to that of the surrounding free flow. Consequently, no moving jams emerge within either the MSP [\(x = 17.9\)~km] or the LSP [\(x = 16.2\)~km], consistent with the linear stability of synchronized flow proven in Sec.~\ref{Anal_Stable}.

\subsection{Implications for Traffic Breakdown at Bottlenecks \label{TB_Bott_Dis}}

Empirical observations confirm that traffic breakdown at a highway bottleneck is an F\(\rightarrow \)S 
transition exhibiting nucleation behavior [Fig.~\ref{20041998_MSP}(a)]. In three-phase traffic theory, this nucleation mechanism is attributed to a spatiotemporal competition between discontinuous overacceleration and speed adaptation (see review~\cite{Kerner2026A}). 

Although discontinuous overacceleration is an inherently nonlinear phenomenon that lies beyond linear stability analysis, our analytical results clarify why traffic breakdown occurs without the overdeceleration-driven linear instability assumed in classical traffic models.

Specifically, as long as inter-vehicle space gaps remain within the indifferent zone  (\ref{g_G_indif_b}), no vehicle overdeceleration occurs. We can illustrate this via proof by contradiction: suppose an overdeceleration instability could occur under conditions~(\ref{g_G_indif_b}). Then, at sufficiently small space gaps (i.e., high vehicle densities), a steady state would become linearly unstable to infinitesimal disturbances, as predicted by classical models. However, this directly contradicts our analytical proof in Sec.~\ref{Anal_Stable}, which demonstrates unconditional linear stability for all space gaps satisfying Eq.~(\ref{g_G_indif_b}), regardless of how high the density is.

\section{Conclusions \label{Con_S}}

1. Contrary to standard traffic flow theory---which predicts a critical flow rate or 
density above which steady traffic becomes linearly unstable---we have proven analytically that within three-phase traffic theory, there is {\it no} threshold flow rate or density for linear instability. Any steady state of free or synchronized flow within the indifferent zone remains
 linearly stable against infinitesimal disturbances, even at maximum flow rate or density satisfying conditions (\ref{g_G_indif_b}). This result does not depend on the positive value of the dynamic sensitivity coefficient in the model (\ref{g_v_g_min1}). 
It also holds for arbitrary steady states within the indifferent zone (\ref{g_G_indif_b})---even those with arbitrary random heterogeneity in space gaps.

2. Because all steady states of free and synchronized flows are linearly stable, infinitesimal fluctuations cannot trigger instability. Consequently, a finite-amplitude disturbance (nucleus) is strictly required to initiate a phase transition.

3. Rather than being a trivial mathematical artifact, the neutral zero-eigenvalue mode
$m=0$ ($\lambda_0 = 0$)   provides the exact physical mechanism enabling a 
vehicle platoon to drift randomly (``walk'') across the 2D steady-state region (\ref{g_G_indif_b}) 
without losing linear stability. Notably, this mechanism holds for general, 
spatially heterogeneous space gaps across the platoon---that is, even for steady states with arbitrary random heterogeneity in space gaps \(g_{j}\).

4. Our analytical results substantiate the three-phase postulate that  moving jams do not necessarily emerge spontaneously within free or synchronized flows.

5. By proving linear stability across all densities within the indifferent zone, our analysis demonstrates why traffic breakdown at bottlenecks does not rely on the classical overdeceleration-driven linear instability mechanism.

6. Because Eqs.~(\ref{g_v_g_min1})--(\ref{g_v_g_min3}) also govern three-phase adaptive cruise control (TPACC)~\cite{Kerner2018A}, these analytical stability guarantees extend directly to automated vehicle platoons.

7. While three-phase traffic models are often perceived as purely numerical and therefore analytically intractable, our concise derivation demonstrates that the core stability and nucleation properties of the theory follow transparently from exact linear stability analysis.

\end{document}